\documentclass[conference, a4paper]{IEEEtran}
\IEEEoverridecommandlockouts

\usepackage{cite}
\usepackage{amsmath,amssymb,amsfonts}
\usepackage{graphicx}
\usepackage{balance}
\usepackage{textcomp}
\usepackage{booktabs}
\usepackage{multirow}
\usepackage{xcolor}
\usepackage{tikz}
\usetikzlibrary{arrows.meta, patterns, decorations.pathreplacing}

\definecolor{logicblue}{HTML}{2B6CB0}
\definecolor{logicorange}{HTML}{DD6B20}
\definecolor{logicpurple}{HTML}{805AD5}
\definecolor{logicred}{HTML}{E53E3E}
\definecolor{logicgreen}{HTML}{38A169}
\definecolor{logiclatent}{HTML}{D9B48F}

\begin{document}

\title{LoGiC: Long-Range Gradient Context for Low-Complexity Overfitted Image Compression}

\author{\IEEEauthorblockN{Martin Benjak \qquad J\"orn Ostermann}
\IEEEauthorblockA{Institut f\"ur Informationsverarbeitung, Leibniz Universit\"at Hannover, Germany \\
benjak@tnt.uni-hannover.de}
}

\maketitle

\begin{abstract}
We propose LoGiC, a long-range gradient context for the autoregressive model (ARM) of overfitted image codecs. The ARM predicts the probability distribution of each latent from already decoded neighboring latents. Its cost grows quadratically with the number of its inputs, which limits it to a few neighbors. LoGiC instead summarizes a large window of decoded latents into only three inputs, derived from the absolute gradients in four directions, and adds only 27 multiply-accumulate operations (MACs) per pixel. It reduces the rate of Cool-Chic~5.0 by 0.8 to 3.1\,\% on Kodak and 0.5 to 2.5\,\% on CLIC~2020. The code is available at \texttt{\small{https://github.com/mbenjak/LoGiC}}.
\end{abstract}

\begin{IEEEkeywords}
Image compression, entropy coding, context modeling, low complexity, per-image overfitting
\end{IEEEkeywords}

\section{Introduction}
\label{sec:introduction}

Overfitted image codecs such as Cool-Chic \cite{ladune2023cool, leguay2025improved, ladune2026coolchic5} represent an image by multi-resolution latent grids and a small neural decoder, both trained jointly for this specific image and signaled in the bitstream. This enables a low decoding complexity at a high rate-distortion performance.

The latent grids make up the largest share of the bitstream and are entropy coded with an autoregressive model (ARM) that predicts each latent and the uncertainty of this prediction from $C$ (typically 8 to 16) already decoded spatial context latents. A larger $C$ captures more dependencies. However, the ARM is a multilayer perceptron (MLP), so its number of parameters grows quadratically with $C$, while the dependencies between latents decrease with their distance. Increasing $C$ therefore adds distant latents that gain little but cost much.

Instead of increasing $C$, several works extend the ARM context in other ways. Some add co-located latents of the coarser grids \cite{kim2024c3, dogaroglu2025multiresolution, ladune2026coolchic5}; others add a hyperprior, i.e., side information that is signaled only to support the entropy coding \cite{benjak2026lance, ladune2026coolchic5}. LC3EM \cite{wang2026lc3em} complements the ARM with a predictor that is fitted by weighted least squares on 40 causal latents and has no transmitted parameters.

\begin{figure*}[tp]
	\centering
	\input{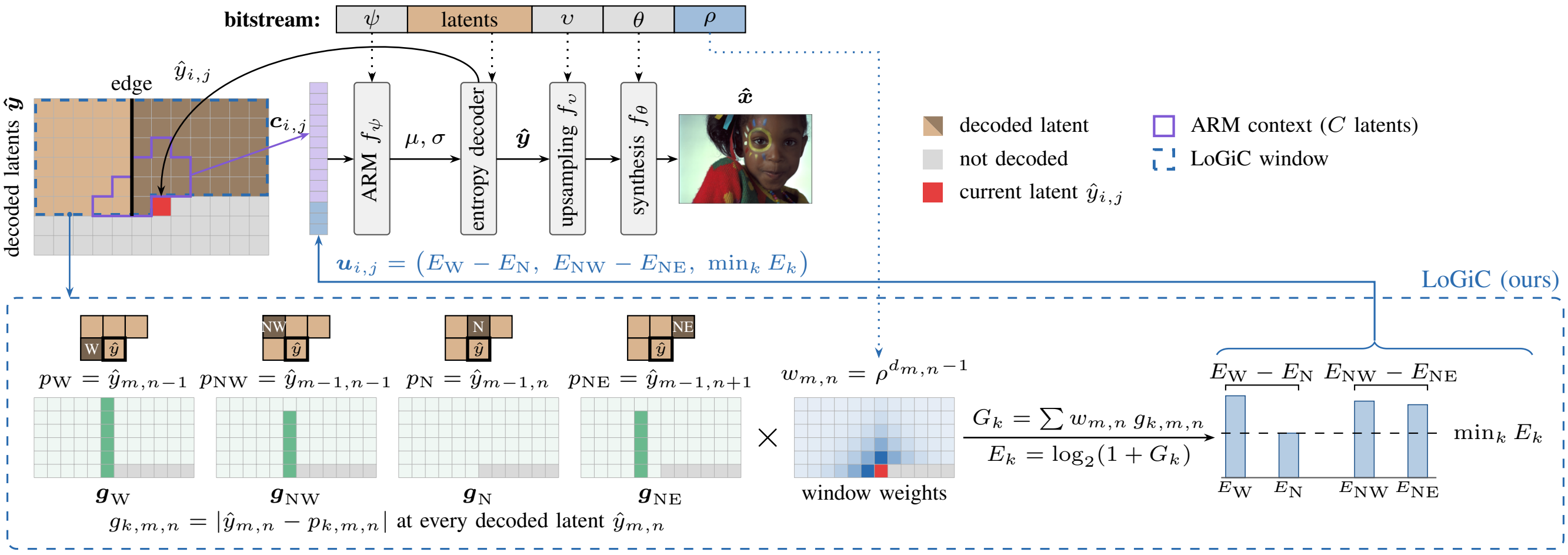}
	\caption{Decoding with LoGiC. Top: the ARM predicts the Laplace parameters $\mu, \sigma$ of the current latent $\hat{y}_{i,j}$. Its inputs are the $C$ spatial context latents $\boldsymbol{c}_{i,j}$ (purple boundary) and the three LoGiC features $\boldsymbol{u}_{i,j}$, which summarize the decoded latents in the window (blue dashed boundary). Bottom: for each direction $k \in \{\mathrm{W}, \mathrm{NW}, \mathrm{N}, \mathrm{NE}\}$, the absolute gradient $g_k$ between a latent $\hat{y}_{m,n}$ (black frame; $m$: row, $n$: column) and its neighbor $p_k$ (dark) is computed at every decoded latent. This gives one gradient map per direction. Each gradient map is weighted by the same window and summed to $G_k$. The window covers the decoded latents of the grid. Its weights decay with the distance $d_{m,n} = |i-m| + |j-n|$ to the current latent $\hat{y}_{i,j}$, at a rate set by the signaled decay $\rho$. In the example, the latents contain a vertical edge (darker: larger values). The gradients of W, NW, and NE are therefore large along the edge, those of N are zero, and $E_\mathrm{N}$ is the minimum.}
	\label{fig:overview}
\end{figure*}

Conventional image coders such as LOCO-I, CALIC, and JPEG~XL \cite{weinberger2000loco, wu1997calic, sneyers2025jpegxl} take a different approach. They accumulate past prediction errors per context or feed back those of the direct neighbors. Feeding back the errors of the ARM is, however, impractical for learned codecs, since each ARM output would then depend on the preceding ones, which prevents parallel training. We therefore propose a long-range gradient context (LoGiC), which uses the absolute errors of four fixed predictors instead. Each predictor copies the neighbor in one direction, so its absolute errors are the absolute gradients of the latents. LoGiC accumulates them over a large window of decoded latents with weights that decrease exponentially with the distance to the current latent (Fig.~\ref{fig:overview}). This allows a recursive computation, so that the decoding cost per latent is independent of the window size. From the four accumulated gradients, LoGiC derives only three ARM inputs. Instead of fitting a second predictor as LC3EM does, LoGiC informs the ARM directly. In contrast to the hyperpriors of LANCE \cite{benjak2026lance} and Cool-Chic~5.0~\cite{ladune2026coolchic5}, LoGiC is backward-adaptive and signals only the learned decay of its window weights.

\section{Overfitted Image Coding with Cool-Chic}
\label{sec:coolchic}
Cool-Chic~4.0 represents an $H \times W$ image by $L=7$ latent grids $\boldsymbol{\hat{y}}_l \in \mathbb{Z}^{H/2^l \times W/2^l}$, $l=0,\dots,L-1$. After entropy decoding, the grids are upsampled to full resolution by $f_\upsilon$ and mapped to the decoded image $\boldsymbol{\hat{x}} = f_\theta(f_\upsilon(\boldsymbol{\hat{y}}))$ by the synthesis $f_\theta$ \cite{leguay2025improved, philippe2024upsampling}. For every latent $\hat{y}_{i,j}$ of a grid, the ARM $f_\psi$ maps $C$ already decoded spatial context latents $\boldsymbol{c}_{i,j}$ to the mean $\mu_{i,j}$ and log-scale $\ln \sigma_{i,j}$ of a Laplace distribution. The ARM is a MLP with two residual hidden layers of width $C$. The integral of the Laplace distribution over the quantization interval gives the probability for the arithmetic coder.

Unlike in autoencoder-based codecs \cite{balle2016end}, the latents are not computed by an analysis network. Instead, all parameters and the latents are overfitted to the image by gradient descent minimizing $\mathrm{D}(\boldsymbol{x}, \boldsymbol{\hat{x}}) + \lambda \mathrm{R}(\boldsymbol{\hat{y}})$. After training, the network parameters are quantized and signaled with exponential-Golomb codes, and the latents are entropy coded with the ARM.

Cool-Chic~5.0 \cite{ladune2026coolchic5} adds a hyperprior as in \cite{benjak2026lance} with hyperlatent grids at $1/16$ to $1/64$ of the image resolution. They are entropy coded like the latents but not used by the synthesis. For the three finest grids, a linear inter-feature context extractor (IFCE) maps the co-located values of all already decoded latent and hyperlatent grids to $F$ features $\boldsymbol{f}_{i,j}$ (six at the high operating point). These are appended to the $C$ spatial context latents. The ARM thus has width $C+F$. Cool-Chic~5.0 also extends the ARM with a linear stabilizer parallel to the hidden layers. It trains the network parameters with a second-order optimizer. Unlike Cool-Chic~4.0, which decodes each grid in raster order, the reference software of Cool-Chic~5.0 decodes the latents in wavefront order, so that several latents are decoded in parallel.

\section{Long-Range Gradient Context}
\label{sec:method}
As shown in Fig.~\ref{fig:overview}, LoGiC accumulates directional gradients of the decoded latents (Section~\ref{sec:errors}) with an exponentially decaying window (Section~\ref{sec:window}), which is computed recursively (Section~\ref{sec:recursion}). Three features derived from them are appended to the ARM inputs (Section~\ref{sec:inputs}).

\subsection{Directional Gradients}
\label{sec:errors}
For every decoded latent $\hat{y}_{m,n}$, a fixed predictor for each direction $k \in \{\mathrm{W}, \mathrm{NW}, \mathrm{N}, \mathrm{NE}\}$ copies the direct neighbor in direction $k$ as the prediction $p_{k,m,n}$. The absolute prediction error is the directional gradient
\begin{equation}
    g_{k,m,n} = |\hat{y}_{m,n} - p_{k,m,n}|,
\end{equation}
where neighbors outside the grid are zero. It shows how well $\hat{y}_{m,n}$ can be predicted from its neighbor in direction $k$.

\subsection{Long-Range Window}
\label{sec:window}
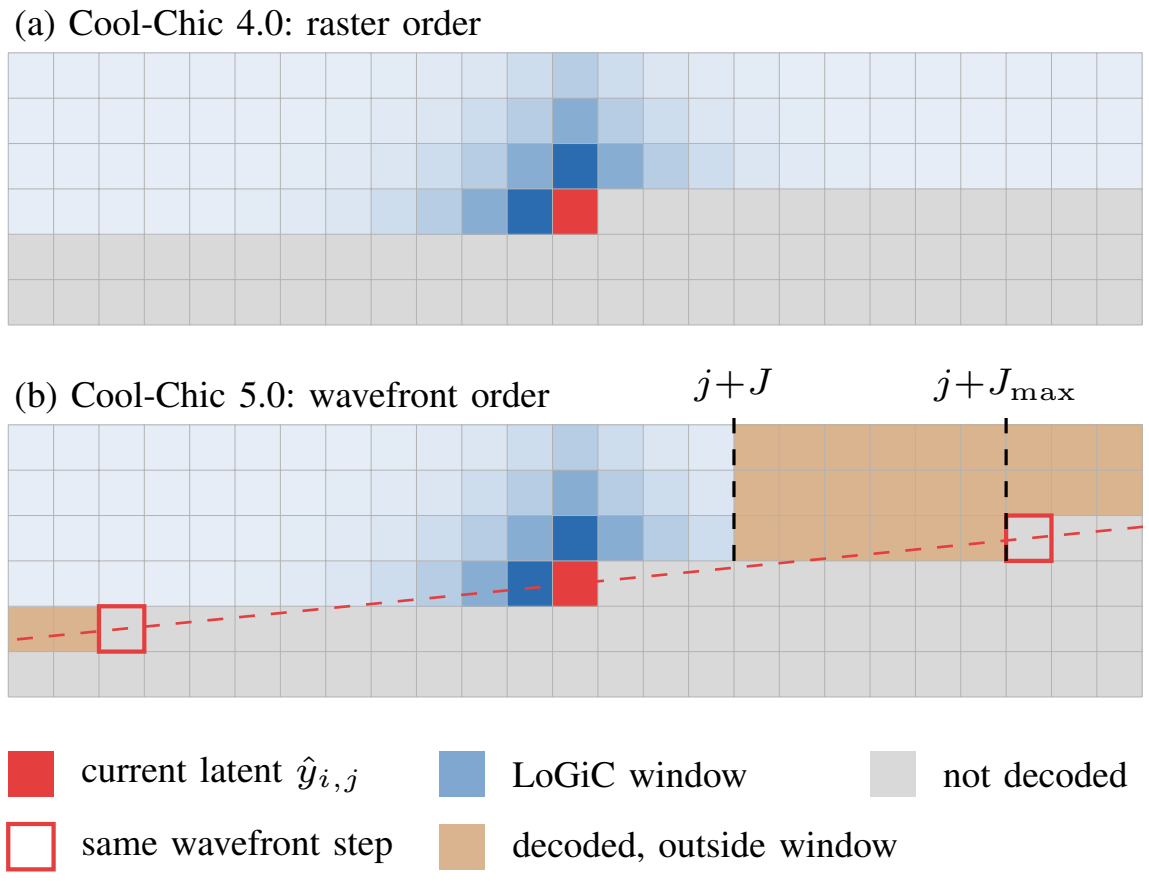
\begin{figure}[tp]
	\centering
	\newcommand{\logicscan}[2]{%
  \foreach \dy in {-2,...,3}{%
    \foreach \dx in {-12,...,12}{%
      \pgfmathtruncatemacro{\dec}{(#1 == 0) ? (((\dy > 0) || ((\dy == 0) && (\dx < 0))) ? 1 : 0) : ((\dx < 10 * \dy) ? 1 : 0)}%
      \pgfmathtruncatemacro{\win}{((\dec == 1) && (\dy >= 0) && ((\dy == 0) || (\dx <= #2))) ? 1 : 0}%
      \pgfmathtruncatemacro{\kind}{((\dx == 0) && (\dy == 0)) ? 0 : ((\win == 1) ? 1 : ((\dec == 1) ? 2 : 3))}%
      \pgfmathtruncatemacro{\w}{(\dy >= 0) ? min(100, 12 + 88 * 0.5^(abs(\dx) + \dy - 1)) : 0}%
      \ifcase\kind
        \fill[logicred] (\dx,\dy) rectangle ++(1,1);%
      \or
        \fill[logicblue!\w!white] (\dx,\dy) rectangle ++(1,1);%
      \or
        \fill[logiclatent] (\dx,\dy) rectangle ++(1,1);%
      \or
        \fill[gray!30] (\dx,\dy) rectangle ++(1,1);%
      \fi
    }%
  }%
  \draw[gray!60, line width=0.15pt, step=1] (-12,-2) grid (13,4);%
}

\begin{tikzpicture}[font=\scriptsize, x=0.3cm, y=0.3cm]
  \logicscan{0}{99}
  \node[anchor=south west, inner sep=1pt] at (-12,4.1) {(a) Cool-Chic 4.0: raster order};

  \begin{scope}[shift={(0,-8.2)}]
    \logicscan{1}{3}
    \foreach \dx/\dy in {10/1, -10/-1}{
      \draw[logicred, line width=0.8pt] (\dx,\dy) rectangle ++(1,1);
    }
    \begin{scope}
      \clip (-12,-2) rectangle (13,4);
      \draw[logicred, dashed, line width=0.5pt] (-19.5,-1.5) -- (20.5,2.5);
    \end{scope}
    \draw[black, dashed, line width=0.6pt] (4,1) -- (4,4.15);
    \node[anchor=south] at (4,4.1) {$j{+}J$};
    \draw[black, dashed, line width=0.6pt] (10,1) -- (10,4.15);
    \node[anchor=south] at (10,4.1) {$j{+}J_{\max}$};
    \node[anchor=south west, inner sep=1pt] at (-12,4.1) {(b) Cool-Chic 5.0: wavefront order};
  \end{scope}

  \begin{scope}[shift={(-12,-12.4)}]
    \fill[logicred] (0,0) rectangle ++(1,1); \node[anchor=west] at (1.2,0.5) {current latent $\hat{y}_{i,j}$};
    \draw[logicred, line width=0.8pt] (0,-1.6) rectangle ++(1,1); \node[anchor=west] at (1.2,-1.1) {same wavefront step};
    \fill[logicblue!60] (9.5,0) rectangle ++(1,1); \node[anchor=west] at (10.7,0.5) {LoGiC window};
    \fill[logiclatent] (9.5,-1.6) rectangle ++(1,1); \node[anchor=west] at (10.7,-1.1) {decoded, outside window};
    \fill[gray!30] (19,0) rectangle ++(1,1); \node[anchor=west] at (20.2,0.5) {not decoded};
  \end{scope}
\end{tikzpicture}
	\caption{Decoded latents and LoGiC window during decoding of $\hat{y}_{i,j}$. (a) The window covers the whole causal half-plane. (b) Cool-Chic~5.0 decodes the latent grid in wavefront order. The latents of one step (red frames) are decoded in parallel. The first row above is only known up to column $j+J_{\max}$, $J_{\max} = 9$, and LoGiC restricts the window to the columns up to $j+J$.}
	\label{fig:wavefront}
\end{figure}

LoGiC accumulates the gradients $g_k$ over a window of decoded latents that extends beyond the $C$ spatial context latents of the ARM. In raster order, the window covers all rows above and the current row to the left (Fig.~\ref{fig:wavefront}a). In the wavefront order of Cool-Chic~5.0, the first row above is only decoded up to column $j+J_{\max}$ with $J_{\max}=9$ (Fig.~\ref{fig:wavefront}b). In this order, the window covers all rows above up to column $j+J$ with $J \le J_{\max}$, and the current row to the left. Within the window, the gradients are weighted with exponentially decaying weights:
\begin{equation}
    G_{k,i,j} = \sum_{(m,n)\ \mathrm{decoded}} \rho^{|i-m| + |j-n| - 1}\, g_{k,m,n}.
    \label{eq:window}
\end{equation}

The decay $0 < \rho < 1$ is learned by gradient descent together with the other parameters, signaled per image, and shared by all grids and directions. It trades off reliability in stationary regions against adaptivity to changes. A small $\rho$ concentrates the weights on the nearby gradients, and a large $\rho$ spreads them over a wide area.

Since the ARM outputs the log-scale $\ln \sigma$, LoGiC maps the accumulated gradients to the log domain:
\begin{equation}
	E_k = \log_2(1 + G_k).
	\label{eq:log_domain}
\end{equation}
The ``$+1$'' keeps $E_k$ at zero when all gradients are zero, i.e., in flat regions, which are common at low rates. We use $\log_2$ because it is the cheapest in integer arithmetic. Other bases would only scale $E_k$ by a constant.

\begin{figure}[tb]
	\centering
	\input{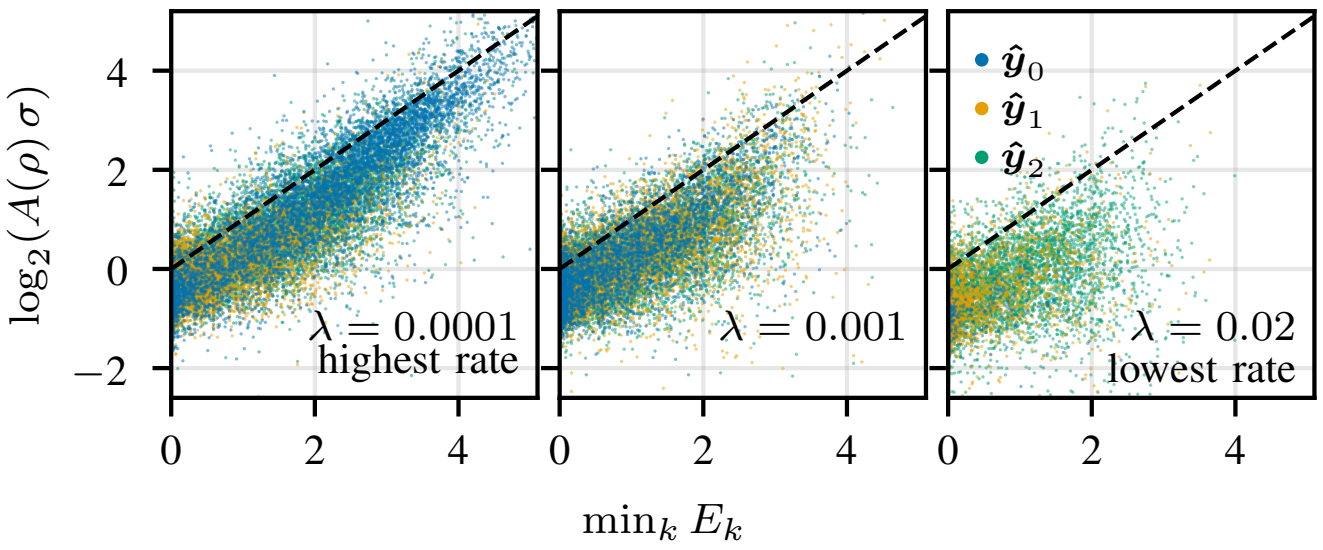}
	\caption{Scale $\sigma$ output by the ARM of Cool-Chic~5.0 (high-20) over $\min_k E_k$ ($\rho = 0.5$, $J = 3$) for the three finest latent grids $\boldsymbol{\hat{y}}_0$ to $\boldsymbol{\hat{y}}_2$ of all Kodak images. Dashed: $\log_2(A(\rho)\,\sigma) = \min_k E_k$.}
	\label{fig:scale}
\end{figure}

The minimum of the $E_k$ estimates the log-scale that the ARM outputs. Let $k^\ast$ be the direction of the smallest accumulated gradient. If the predictor $p_{k^\ast}$ is locally about as accurate as the ARM mean $\mu$, then $G_{k^\ast}/A(\rho)$ is approximately a weighted mean of $|\hat{y} - \mu|$ over the window. Here, $A(\rho) = (2-\rho^{J+1})/(1-\rho)^2$ is the sum of the window weights, with $J = \infty$ in raster order. Since the scale of a Laplace distribution is $\sigma = \mathrm{E}\,|\hat{y} - \mu|$, $G_{k^\ast} \approx A(\rho)\,\sigma$. As $\log_2$ is monotonic, it follows that
\begin{equation}
    \min_k E_k = \log_2\!\left(1 + \min_k G_k\right) \approx \log_2\!\left(1 + A(\rho)\,\sigma\right).
    \label{eq:min_e}
\end{equation}
Rounding the latents to integers makes small gradients vanish, so $G_{k^\ast}$ is smaller than $A(\rho)\,\sigma$ for small $\sigma$. The $+1$ approximately compensates for this, so that $\min_k E_k$ is mostly linear in $\log_2 \sigma$. Fig.~\ref{fig:scale} shows this relation for the ARM of Cool-Chic~5.0, trained without LoGiC, at high-20 on Kodak \cite{kodak}. At high rates (left plot in Fig.~\ref{fig:scale}), $\log_2(A(\rho)\,\sigma) = \min_k E_k$ (dashed line) runs parallel to the regression line of the points, about 0.7 below it, since $p_{k^\ast}$ is less accurate than $\mu$. At low rates, most $E_k$ are close to zero and the relation weakens.

The pattern of the four $E_k$ describes the orientation of the local structure. At a vertical edge, for example, $G_\mathrm{W}$, $G_\mathrm{NW}$, and $G_\mathrm{NE}$ are large and $G_\mathrm{N}$ is small (Fig.~\ref{fig:overview}). LoGiC captures the orientation in two differences, $E_\mathrm{W} - E_\mathrm{N}$, which compares the horizontal with the vertical gradients, and $E_\mathrm{NW} - E_\mathrm{NE}$, which compares the two diagonal directions. In active regions, they are logarithms of ratios of accumulated gradients and thus invariant to a common offset of the $E_k$. They thus describe the orientation independently of the scale, which $\min_k E_k$ estimates.

\begin{figure*}[tp]
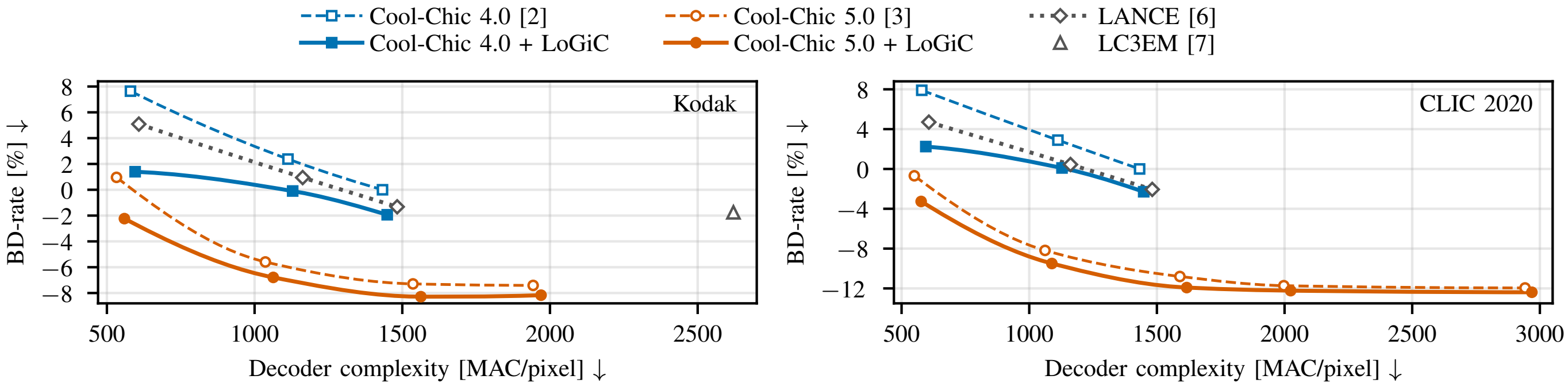

	\centering
	\input{fig/plots/rd_legend.pgf}\\[2pt]
	\begin{minipage}[c]{0.495\textwidth}\centering\input{fig/plots/rd_kodak.pgf}\end{minipage}\hfill
	\begin{minipage}[c]{0.495\textwidth}\centering\input{fig/plots/rd_clic2020.pgf}\end{minipage}
	\caption{BD-rate vs. Cool-Chic~4.0 at its high operating point over decoder complexity on Kodak (left) and CLIC~2020 (right). The points of the Cool-Chic curves, with and without LoGiC, are the three operating points of Cool-Chic~4.0 \cite{leguay2025improved} and the operating points of Cool-Chic~5.0 in Table~\ref{tab:op5}. LC3EM is shown without its latent rounding refinement, as reported in \cite{wang2026lc3em}.}
	\label{fig:rd}
\end{figure*}

\subsection{Efficient Window Computation}
\label{sec:recursion}
Computing $G_{k,i,j}$ directly with Eq.~\eqref{eq:window} requires a sum over all decoded latents for each latent. The computational cost thus grows quadratically with the number of latents. Since the weights decay exponentially, LoGiC instead computes $G_{k,i,j}$ with recursive filters at a constant cost per latent. In the following, the index $k$ is omitted. While a row is decoded, a first-order recursive filter runs along it from left to right,
\begin{equation}
    \overrightarrow{h}_{i,j} = g_{i,j} + \rho \overrightarrow{h}_{i,j-1} = \sum_{n \le j} \rho^{j-n} g_{i,n}.
\end{equation}
Each step multiplies all gradients accumulated so far by $\rho$ once. Hence, $\overrightarrow{h}_{i,j}$ contains all gradients of the row up to column $j$, with weights that decay with their distance. For each completely decoded row, a second filter runs from right to left and accumulates the gradients from column $j$ to the end of the row,
\begin{equation}
    \overleftarrow{h}_{i,j} = g_{i,j} + \rho \overleftarrow{h}_{i,j+1} = \sum_{n \ge j} \rho^{n-j} g_{i,n}.
\end{equation}
Since both filters contain $g_{i,j}$, the horizontally filtered row is
\begin{equation}
    h_{i,j} = \overrightarrow{h}_{i,j} + \overleftarrow{h}_{i,j} - g_{i,j} = \sum_{n} \rho^{|j-n|} g_{i,n}.
\end{equation}

The weights in Eq.~\eqref{eq:window} are separable, $\rho^{|i-m|+|j-n|-1} = \rho^{|i-m|-1}\rho^{|j-n|}$. After the horizontal weighting in $h_{i,j}$, a third recursive filter applies the vertical weighting. It runs down each column over the rows above,
\begin{equation}
    v_{i,j} = h_{i-1,j} + \rho v_{i-1,j} = \sum_{m < i} \rho^{i-1-m} h_{m,j}.
\end{equation}
Each column has its own vertical filter, so moving to the next latent of a row requires one update in the next column. The values of $\overrightarrow{h}$, $\overleftarrow{h}$, and $v$ outside the grid are zero. In the current row, only the latents to the left are decoded, and their gradients are accumulated in $\overrightarrow{h}_{i,j-1}$. Hence, $G_{i,j} = v_{i,j} + \overrightarrow{h}_{i,j-1}$ equals Eq.~\eqref{eq:window} exactly, and the decoding of each latent requires one update of each of the three filters.

In wavefront order (Fig.~\ref{fig:wavefront}b), the row above is not completely decoded when $\hat{y}_{i,j}$ is decoded, and $\overleftarrow{h}$ is therefore not available. Instead, the row above contributes the gradients up to column $j$ through $\overrightarrow{h}_{i-1,j}$ and the next $J$ gradients through an explicit sum. Thus, $\overrightarrow{h}_{i-1,j} + \sum_{t=1}^{J} \rho^t g_{i-1,j+t}$ replaces $h_{i-1,j}$ in $v_{i,j}$. Since $J$ is fixed, the cost per latent stays constant.

\subsection{ARM Inputs}
\label{sec:inputs}
The ARM receives the three LoGiC features $\boldsymbol{u}_{i,j} = (E_\mathrm{W} - E_\mathrm{N},\ E_\mathrm{NW} - E_\mathrm{NE},\ \min_k E_k)_{i,j}$, appends them to the context, and computes $(\mu_{i,j}, \ln\sigma_{i,j}) = f_\psi(\boldsymbol{c}_{i,j}, \boldsymbol{u}_{i,j})$, or $f_\psi(\boldsymbol{c}_{i,j}, \boldsymbol{f}_{i,j}, \boldsymbol{u}_{i,j})$ in Cool-Chic~5.0. Since the LoGiC features summarize the distant latents, they replace the three most distant spatial context latents of the Cool-Chic version that LoGiC is based on. With the remaining $C$ spatial context latents, the width is $W = C+3$, and $W = C+F+3$ in Cool-Chic~5.0. This keeps the width and thus the cost of the ARM unchanged, so the window is the only additional decoder complexity. Per latent, three recursive filters are updated per direction $k$ for the LoGiC window in raster order, which needs $4 \cdot 3 = 12$ multiply-accumulate operations (MACs). In wavefront order, two filters and the explicit sum over $J$ gradients need $4(2+J) = 20$ MACs with $J=3$. With about 1.33 latents per pixel, LoGiC thus adds 16~MAC/pixel to Cool-Chic~4.0 and 27~MAC/pixel to Cool-Chic~5.0.

\section{Evaluation}
\label{sec:evaluation}

\begin{table}[!tbp]
\caption{Number of channels of the first synthesis layer and ARM configuration for the operating points of Cool-Chic~5.0. $F$ is the number of IFCE features and $C$ the number of spatial context latents. $^\ast$Operating point identical to \cite{ladune2026coolchic5}.}
\label{tab:op5}
\centering
\setlength{\tabcolsep}{4pt}
\begin{tabular}{lccccc}
\toprule
 & & \multicolumn{2}{c}{Cool-Chic 5.0} & \multicolumn{2}{c}{+ LoGiC} \\
\cmidrule(lr){3-4} \cmidrule(lr){5-6}
Op.\ point & Synthesis & $F$ & $C$ & $F$ & $C$ \\
\midrule
low-9 & 8 & 2 & 7 & 2 & 4 \\
medium-14$^\ast$ & 16 & 4 & 10 & 4 & 7 \\
high-16 & 48 & 6 & 10 & 6 & 7 \\
high-20$^\ast$ & 48 & 6 & 14 & 6 & 11 \\
very high-26$^\ast$ & 64 & 6 & 20 & 6 & 17 \\
\bottomrule
\end{tabular}
\end{table}

\begin{table}[!tbp]
\caption{Decoder complexity and BD-rate of Cool-Chic~4.0 and Cool-Chic~5.0 with LoGiC on Kodak and CLIC~2020 against the same Cool-Chic version without LoGiC at the same operating point. Like in \cite{ladune2026coolchic5}, very high-26 is evaluated on CLIC~2020 only.}
\label{tab:complexity}
\centering
\setlength{\tabcolsep}{6pt}
\begin{tabular}{lcccc}
\toprule
 & \multicolumn{2}{c}{MAC/pixel} & \multicolumn{2}{c}{BD-rate [\%]} \\
\cmidrule(lr){2-3} \cmidrule(lr){4-5}
Op.\ point & Kodak & CLIC & Kodak & CLIC \\
\midrule
\multicolumn{5}{c}{\textit{Cool-Chic 4.0 + LoGiC (adds 16 MAC/pixel)}} \\
\cmidrule(lr){1-5}
low & 596 & 595 & $-5.75$ & $-5.08$ \\
medium & 1129 & 1128 & $-2.40$ & $-2.68$ \\
high & 1449 & 1448 & $-1.94$ & $-2.29$ \\
\midrule
\multicolumn{5}{c}{\textit{Cool-Chic 5.0 + LoGiC (adds 27 MAC/pixel)}} \\
\cmidrule(lr){1-5}
low-9 & 559 & 577 & $-3.13$ & $-2.53$ \\
medium-14 & 1063 & 1089 & $-1.27$ & $-1.40$ \\
high-16 & 1563 & 1617 & $-1.07$ & $-1.21$ \\
high-20 & 1970 & 2024 & $-0.82$ & $-0.55$ \\
very high-26 & -- & 2969 & -- & $-0.49$ \\
\bottomrule
\end{tabular}

\end{table}

We implemented LoGiC in both Cool-Chic~4.0 and Cool-Chic~5.0 and refer to the resulting codecs as Cool-Chic~4.0~+~LoGiC and Cool-Chic~5.0~+~LoGiC. Each of them uses the architecture and training settings of the Cool-Chic version it is based on, with three spatial context latents replaced by the LoGiC features. All four codecs were trained for 100\,000 iterations. We evaluate Cool-Chic~4.0 and Cool-Chic~4.0~+~LoGiC at the three operating points of \cite{leguay2025improved}, and Cool-Chic~5.0 and Cool-Chic~5.0~+~LoGiC at the five operating points in Table~\ref{tab:op5}.

The datasets are Kodak \cite{kodak} and CLIC~2020 professional validation \cite{clic2020}, with $\lambda \in \{0.0001, 0.0004, 0.001, 0.004, 0.02\}$. Rates are computed from the file sizes. We report Bj{\o}ntegaard-delta rates (BD-rates) \cite{bjontegaard2001calculation} based on the peak signal-to-noise ratio (PSNR) in the RGB domain, averaged over the images. We also compare with LC3EM \cite{wang2026lc3em}, using its reported BD-rates, and with LANCE \cite{benjak2026lance}, whose BD-rates we compute from its rate-distortion points.
\subsection{Rate-Distortion-Complexity Performance}
Fig.~\ref{fig:rd} shows BD-rate against decoder complexity, and Table~\ref{tab:complexity} gives the BD-rate of LoGiC against the Cool-Chic version it is based on at the same operating point. LoGiC adds 16~MAC/pixel to Cool-Chic~4.0 and 27~MAC/pixel to Cool-Chic~5.0. With LoGiC, both Cool-Chic versions have a better trade-off between BD-rate and decoder complexity, i.e., a lower BD-rate at the same decoder complexity and a lower decoder complexity at the same BD-rate.

LoGiC achieves higher gains at operating points with lower complexity. This is to be expected, since a larger ARM can partly derive the information that LoGiC provides by itself. LoGiC, however, provides it at a much lower cost. From high-16 to high-20, only the ARM of Cool-Chic~5.0 is enlarged, which adds 407~MAC/pixel. LoGiC adds only 27~MAC/pixel to high-16 and achieves a lower BD-rate than Cool-Chic~5.0 high-20 on both datasets.

LANCE \cite{benjak2026lance} reduces the rate of Cool-Chic~4.0 by 1.3 to 2.4\,\% on Kodak and 2.1 to 2.9\,\% on CLIC~2020 with 28 to 49 additional MAC/pixel, less than LoGiC at every operating point. LC3EM \cite{wang2026lc3em} reports 1.75\,\% at the high operating point on Kodak with 1188 additional MAC/pixel, where LoGiC achieves 1.94\,\% with 16.

\subsection{Ablation}
\begin{figure}[tb]
	\centering
	\input{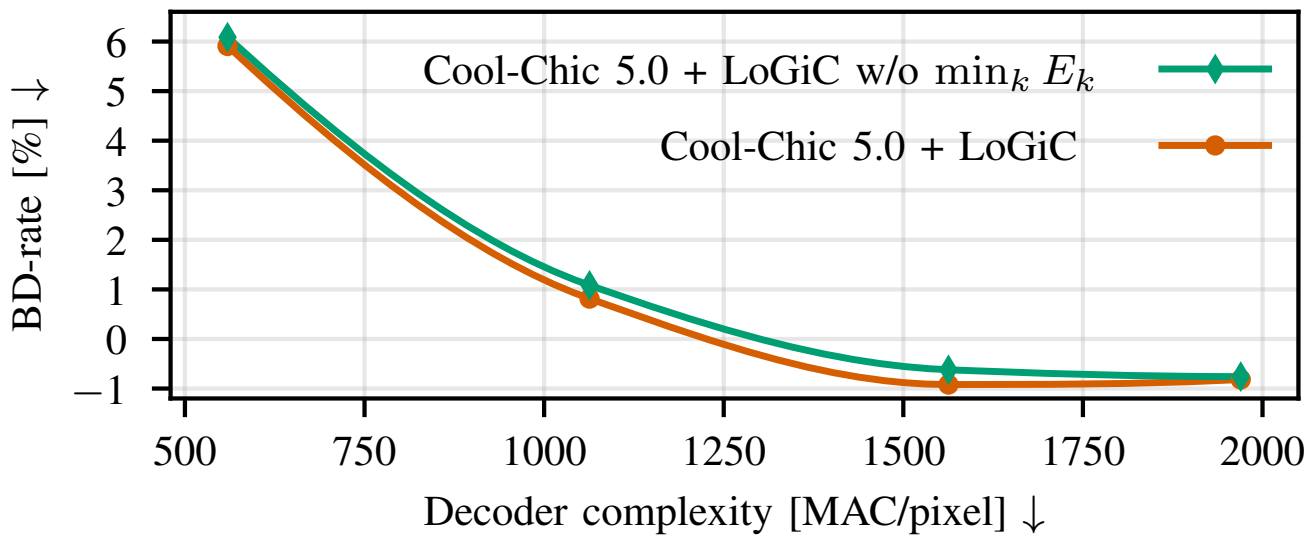}
	\caption{BD-rate vs. Cool-Chic~5.0 at high-20 over decoder complexity on Kodak, for Cool-Chic~5.0~+~LoGiC with and without $\min_k E_k$. Without $\min_k E_k$, one more spatial context latent keeps the ARM width.}
	\label{fig:min}
\end{figure}

Table~\ref{tab:ablation} examines the design choices of Cool-Chic~5.0~+~LoGiC at high-20 on Kodak. If the ARM receives the four $E_k$ instead of the differences $E_{\mathrm{W}} - E_{\mathrm{N}}$ and $E_{\mathrm{NW}} - E_{\mathrm{NE}}$, the gain drops to 0.22\,\%. Each additional LoGiC input replaces a spatial context latent, since the ARM width is fixed. The four $E_k$ thus cost two more spatial context latents than the two differences, whose information the ARM could derive from the four $E_k$ itself. With only $\min_k E_k$, it drops to 0.11\,\%. At high-20, removing $\min_k E_k$ hardly changes the gain, since the large ARM can derive the information of $\min_k E_k$ largely by itself. Fig.~\ref{fig:min} shows that the smaller ARMs of the lower operating points cannot do so, and $\min_k E_k$ lowers their BD-rate by 0.2 to 0.3 percentage points. This agrees with the motivation of $\min_k E_k$ as an estimate of the log-scale that the ARM outputs (Fig.~\ref{fig:scale}).

The window omits the latents right of column $j+J$ in the rows above, which carry the share $\rho^{J+1}/2$ of the weight. At the median $\rho = 0.42$ on Kodak, this is 21\,\% for $J=0$ and 1.6\,\% for $J=3$. Accordingly, the gain is lower for $J=0$, while all $J \ge 1$ perform similarly. We use $J=3$, which covers almost the entire weight.

\begin{table}[!tbp]
\caption{Ablation of Cool-Chic~5.0~+~LoGiC ($J=3$) at high-20 on Kodak. For each variant, the table gives the BD-rate against Cool-Chic~5.0 and the decoder complexity. $C$ is the number of spatial context latents. All variants have the same ARM width.}
\label{tab:ablation}
\centering
\setlength{\tabcolsep}{3pt}
\begin{tabular}{lcccc}
\toprule
 & LoGiC & & BD-rate & MAC/ \\
Variant & inputs & $C$ & [\%] & pixel \\
\midrule
Cool-Chic 5.0 & 0 & 14 & 0 & 1943 \\
Cool-Chic 5.0 + LoGiC & 3 & 11 & $-0.82$ & 1970 \\
\midrule
\multicolumn{5}{l}{\textit{ARM inputs}} \\
\quad four $E_k$ and $\min_k E_k$ & 5 & 9 & $-0.22$ & 1970 \\
\quad two $\Delta E_k$ w/o $\min_k E_k$ & 2 & 12 & $-0.76$ & 1970 \\
\quad only $\min_k E_k$ & 1 & 13 & $-0.11$ & 1970 \\
\multicolumn{5}{l}{\textit{Window}} \\
\quad up to column $j$ ($J=0$) & 3 & 11 & $-0.65$ & 1954 \\
\quad up to column $j+1$ ($J=1$) & 3 & 11 & $-0.72$ & 1959 \\
\quad up to column $j+2$ ($J=2$) & 3 & 11 & $-0.77$ & 1964 \\
\bottomrule
\end{tabular}

\end{table}

\section{Conclusion}
\label{sec:conclusion}
We proposed LoGiC, a long-range gradient context for overfitted image codecs. It summarizes the decoded latents into three features derived from their accumulated gradients, which replace three spatial context latents of the autoregressive entropy model. LoGiC thus adds only 16 to 27~MAC/pixel. It reduces the rate of Cool-Chic~4.0 by 1.9 to 5.8\,\% and that of Cool-Chic~5.0 by 0.5 to 3.1\,\%. At the high operating point on Kodak, it outperforms the entropy model of LC3EM \cite{wang2026lc3em} with 16 instead of 1188 additional MAC/pixel.

\section*{Acknowledgment}
The authors used Claude Opus 5.5 (Anthropic) to assist with the implementation of the experimental code, the figures, and the writing of the abstract and Sections I--V. The authors reviewed, verified, and edited all AI-generated content and take full responsibility for it.

\balance
\bibliographystyle{IEEEtran}
\bibliography{refs}

\begin{thebibliography}{10}
\providecommand{\url}[1]{#1}
\csname url@samestyle\endcsname
\providecommand{\newblock}{\relax}
\providecommand{\bibinfo}[2]{#2}
\providecommand{\BIBentrySTDinterwordspacing}{\spaceskip=0pt\relax}
\providecommand{\BIBentryALTinterwordstretchfactor}{4}
\providecommand{\BIBentryALTinterwordspacing}{\spaceskip=\fontdimen2\font plus
\BIBentryALTinterwordstretchfactor\fontdimen3\font minus
  \fontdimen4\font\relax}
\providecommand{\BIBforeignlanguage}[2]{{%
\expandafter\ifx\csname l@#1\endcsname\relax
\typeout{** WARNING: IEEEtran.bst: No hyphenation pattern has been}%
\typeout{** loaded for the language `#1'. Using the pattern for}%
\typeout{** the default language instead.}%
\else
\language=\csname l@#1\endcsname
\fi
#2}}
\providecommand{\BIBdecl}{\relax}
\BIBdecl

\bibitem{ladune2023cool}
T.~Ladune, P.~Philippe, F.~Henry, G.~Clare, and T.~Leguay, ``Cool-chic:
  Coordinate-based low complexity hierarchical image codec,'' in
  \emph{Proceedings of the IEEE/CVF International Conference on Computer
  Vision}, 2023, pp. 13\,515--13\,522.

\bibitem{leguay2025improved}
T.~Leguay, T.~Ladune, P.~Philippe, and O.~Deforges, ``Improved encoding for
  overfitted video codecs,'' \emph{arXiv preprint arXiv:2501.16976}, 2025.

\bibitem{ladune2026coolchic5}
T.~Ladune, P.~Philippe, P.~Jaffuer, T.~Blard, S.~Kervadec, F.~Henry, and
  G.~Clare, ``Cool-chic 5.0: Faster encoding and inter-feature entropy modeling
  for overfitted image compression,'' \emph{arXiv preprint arXiv:2605.02726},
  2026.

\bibitem{kim2024c3}
H.~Kim, M.~Bauer, L.~Theis, J.~R. Schwarz, and E.~Dupont, ``C3:
  High-performance and low-complexity neural compression from a single image or
  video,'' in \emph{Proceedings of the IEEE/CVF Conference on Computer Vision
  and Pattern Recognition}, 2024, pp. 9347--9358.

\bibitem{dogaroglu2025multiresolution}
H.~B. Dogaroglu, C.~E. Wiedemann, and E.~Steinbach, ``Multiresolution contexts
  for implicit neural codecs,'' in \emph{Picture Coding Symposium (PCS)}, 2025.

\bibitem{benjak2026lance}
M.~Benjak and J.~Ostermann, ``{LANCE}: Locally adaptive neural context
  estimation for overfitted image compression,'' \emph{IEEE Transactions on
  Circuits and Systems for Video Technology}, 2026.

\bibitem{wang2026lc3em}
H.~Wang, J.~Huo, F.~Yang, S.~Wan, and F.~Yang, ``{LC3EM}: Long-range context
  extrapolation enhanced entropy model for coordinate-based overfitting image
  codecs,'' \emph{arXiv preprint arXiv:2609.29192}, 2026.

\bibitem{weinberger2000loco}
M.~J. Weinberger, G.~Seroussi, and G.~Sapiro, ``The {LOCO-I} lossless image
  compression algorithm: principles and standardization into {JPEG-LS},''
  \emph{IEEE Transactions on Image Processing}, vol.~9, no.~8, pp. 1309--1324,
  2000.

\bibitem{wu1997calic}
X.~Wu and N.~Memon, ``Context-based, adaptive, lossless image coding,''
  \emph{IEEE Transactions on Communications}, vol.~45, no.~4, pp. 437--444,
  1997.

\bibitem{sneyers2025jpegxl}
J.~Sneyers, J.~Alakuijala, L.~Versari, Z.~Szabadka, S.~Boukortt,
  A.~Cohen-Tidhar, M.~Firsching, E.~Kliuchnikov, T.~Lev-Ami, E.~Portis,
  T.~Richter, and O.~Watanabe, ``The {JPEG XL} image coding system: History,
  features, coding tools, design rationale, and future,'' arXiv:2506.05987,
  2025.

\bibitem{philippe2024upsampling}
P.~Philippe, T.~Ladune, G.~Clare, F.~Henry, T.~Blard, and T.~Leguay,
  ``Upsampling improvement for overfitted neural coding,'' \emph{arXiv preprint
  arXiv:2411.19249}, 2024.

\bibitem{balle2016end}
J.~Ball{\'e}, V.~Laparra, and E.~P. Simoncelli, ``End-to-end optimized image
  compression,'' in \emph{International Conference on Learning Representations
  (ICLR)}, 2017.

\bibitem{kodak}
\BIBentryALTinterwordspacing
Kodak image dataset. Accessed: Sep. 7, 2021. [Online]. Available:
  \url{http://r0k.us/graphics/kodak/}
\BIBentrySTDinterwordspacing

\bibitem{clic2020}
\BIBentryALTinterwordspacing
(2020) {Workshop and Challenge on Learned Image Compression (CLIC) 2020}.
  Accessed: Jun. 10, 2025. [Online]. Available:
  \url{https://archive.compression.cc/2021/tasks/index.html}
\BIBentrySTDinterwordspacing

\bibitem{bjontegaard2001calculation}
G.~Bj{\o}ntegaard, ``Calculation of average {PSNR} differences between
  {RD}-curves,'' ITU-T SG16/Q6 VCEG, Austin, TX, USA, Tech. Rep. VCEG-M33,
  2001.

\end{thebibliography}

\end{document}